# Broadband Low-Repetition-Rate Electro-Optic Combs in Thin-Film Lithium Niobate

Xiangzhi Xie[1,5,*], Zeyu Luo[1,5], Haochuan Li[1], Zhaoting Geng[2], Yifan Wu[1], Zhaoxi Chen[1,3], Yuansong Zeng[1], Yikun Chen[1], Yuansheng Tao[1], Yitian Tong[2], Huaying Liu[1], Ke Zhang[3], Wenzhao Sun[4], Hanke Feng[1], Chao Xiang[2], and Cheng Wang[1,*]

[1] *Department of Electrical Engineering & State Key Laboratory of Terahertz and Millimeter Waves, City University of Hong Kong, Kowloon, Hong Kong, China*

[2] *Department of Electrical and Computer Engineering and State Key Laboratory of Optical Quantum Materials, The University of Hong Kong, Hong Kong, China*

[3] *Rhinoptix Technology Limited, 1 Aicheng Street, Yuhang District, Hangzhou, China.*

[4] *City University of Hong Kong (Dongguan), Dongguan 523808, Guangdong, China*

[5] *The authors contributed equally to this work*

*Corresponding author e-mail address: XZ.Xie@cityu.edu.hk; cwang257@cityu.edu.hk

## Abstract

Optical frequency combs (OFCs) connect the frequency and time domains of light through evenly spaced and mutually coherent spectral lines, forming the cornerstone of modern spectro-temporal photonics. Established comb technologies predominantly operate at repetition rates either in the megahertz regime or well beyond a few gigahertz (GHz), largely constrained by their respective cavity sizes, leaving a significant repetition-rate gap near 1 GHz. In this regime, broadband integrated OFCs with repetition-rate tunability are particularly attractive as they could offer dense spectral sampling in the frequency domain and high peak power in the time domain, simultaneously. Here we fill this low-repetition-rate gap using non-resonant electro-optic combs with more than 300 spectral lines and significant repetition-rate tunability. We achieve this through a wafer-scale, die-stitched thin-film lithium niobate technology that extends the effective on-chip electro-optic phase-modulation length to 13 cm, leading to an ultralow half-wave voltage of 0.46 V. Through dispersion from a silicon nitride chirped spiral Bragg grating, we further compress the comb into a 2.3-ps Fourier-transform-limited pulse train with a record temporal compression ratio of 84. The high peak power in time domain enables pulse-enhanced second-harmonic generation and efficient visible comb generation in a periodically poled lithium niobate waveguide, with a measured 14.2-fold efficiency enhancement relative to continuous-wave (CW) pumping. We finally leverage the dense, broadband and tunable comb lines in the spectral domain to demonstrate phase-locked dual-comb spectroscopy, enabling acetylene detection with 1.8-GHz sensing resolution and a stitched spectral coverage of 20 nm. This work opens vast opportunities in the 1-GHz repetition regime to the OFC community, with significant potential for high-efficiency nonlinear photonics and high-resolution optical metrology.

## Introduction

Optical frequency combs (OFCs), with evenly spaced, phase-coherent spectral lines and ultrashort temporal pulse trains [1,2], provide essential spectro-temporal coherence for a variety of applications including nonlinear photonics [3,4], optical metrology [5,6], optical computing [7,8], microwave photonics [9,10], and quantum photonics [11]. Traditional OFCs based on free-space or fiber-based mode-locked lasers typically operate at repetition rates of tens to hundreds of megahertz (MHz), largely determined by their bulky cavity sizes [12]. By contrast, recently emerging integrated OFCs based on Kerr microresonators or chip-scale mode-locked lasers usually feature repetition rates in the tens-to-hundreds-of-gigahertz regime [13,14]. This leaves a significantly underexplored repetition-rate regime near 1 gigahertz (GHz) between bulk and integrated comb platforms, as shown in Fig. 1a. Accessing the few-gigahertz regime is challenging for both bulk and integrated platforms because it requires operation outside their favorable cavity-length ranges. In bulk systems, the sub-meter cavities required at gigahertz repetition rates provide limited round-trip gain and may compromise robust mode locking [15]. In integrated platforms, on the other hand, such cavity sizes significantly exceed those of typical microresonators, leading to lowered finesse, increased mode volume, and high parametric-oscillation threshold for Kerr combs [16], as well as degrading round-trip gain-to-loss balance and reducing fabrication tolerance in chip-scale mode-locked lasers [17]. Achieving broadband integrated OFCs in this low-repetition regime, however, is particularly attractive in many practical use cases. In the temporal domain, a lower repetition rate means less frequently appearing pulses, which allows the concentration of more energy into each pulse [18]. Combined with a broad comb span that leads to a high temporal compression ratio, i.e. the ratio between period and pulse duration, this enables pulse generation with high energy and high peak power at the same time [3,4,19]. In the frequency domain, smaller comb spacing leads to denser spectral sampling resolution in applications like spectroscopy [6].

To fully unlock these application prospects, an ideal broadband low-repetition comb should also feature tunable repetition rate and center wavelength. For example, dual-comb spectroscopy uses two mutually coherent combs with slightly different repetition rates to map an optical spectrum into the radio-frequency domain. The ability to precisely choose and tune the repetition rates of the two combs is essential to ensure the mapped spectrum fits within the detector bandwidth while balancing acquisition time against the alias-free optical span [6,20], whereas central wavelength tunability allows the flexible sensing of different chemicals. In the temporal domain, repetition-rate tunability enables synchronous pumping of cavity-based nonlinear photonic systems through precise alignment of the pulse train period with the cavity round-trip time, leading to dramatically improved nonlinear interaction strengths [3,4,19]. However, achieving meaningful repetition-rate tunability is highly challenging, if not impossible, in all cavity-based integrated OFCs, including microresonator Kerr combs [21–23], chip-scale mode-locked lasers [24], and resonant electro-optic (EO) combs [25–27], due to their fixed cavity sizes post fabrication, as summarized in Fig.1b.

Non-resonant EO combs are well-known solutions to achieve broad repetition-rate and center-wavelength tunability, since their comb spacing is electronically defined and their operation wavelength is insensitive to pump detuning [28]. In principle, a broadband EO comb can be generated by phase modulating an optical carrier with sufficiently large modulation index. However, generating low-repetition-rate EO combs with hundreds of lines remains challenging on both traditional bulk lithium niobate (LN) and emerging thin-film lithium niobate (TFLN) platforms. Conventional EO combs are typically generated by cascading off-the-shelf EO modulators, where the weak EO interaction strength in bulk LN platform restricts the achievable modulation depth and thus the comb-line count [28,29]. By contrast, the TFLN platform provides tightly confined and low-loss optical waveguides with enhanced EO efficiency, leading to significantly lowered voltage-length products and improved high-frequency performances [30–32]. Nanophotonic integration also enables chip-scale designs for further extended effective interaction length through optical recycling [33–36], mode multiplexing [35,37], folded RF electrodes [38,39], and cascaded modulators [5,36,40]. To date, TFLN EO combs have substantially outperformed their bulk counterparts at high frequencies (> 25 GHz), consistently generating several tens of comb lines using a single phase modulator [33–35,38]. However, the benefits of TFLN EO combs have not been fully capitalized at lower frequencies – although modulation performance should in principle improve due to reduced RF loss, generating hundreds of comb lines at low repetition-rates remains challenging. This is because the overall modulation lengths in chip-scale EO combs are typically limited to a few centimeters, within which the overall RF loss only differs modestly between the high-frequency and low-frequency regimes [33,41]. As a result, lowering the drive frequency alone does not substantially increase the modulation index [41]. To access the low-repetition regime with hundreds of comb lines and repetition-rate tunability, it is therefore essential to design an EO modulator with significantly extended interaction length and optimized electrode performance at low frequencies.

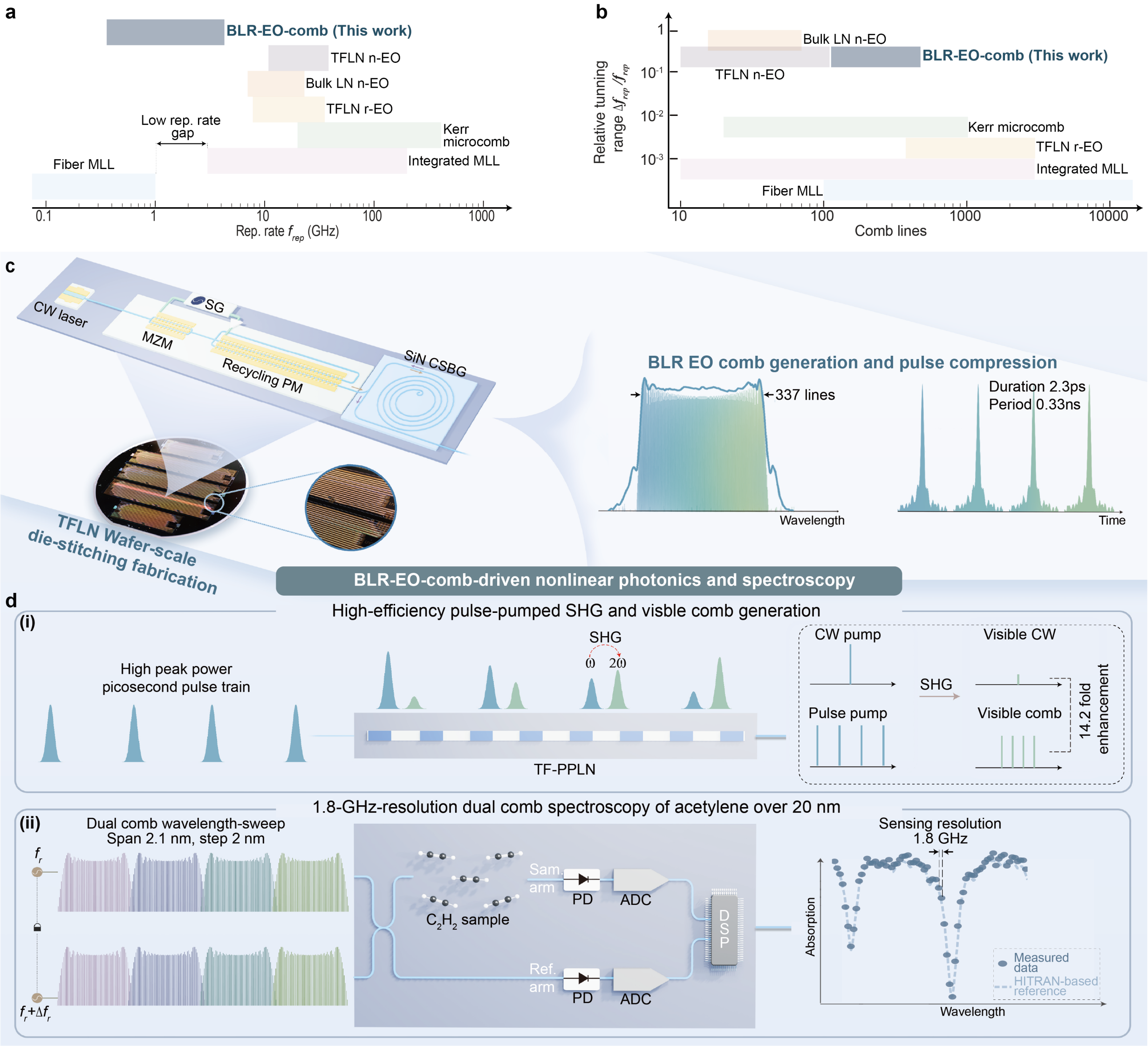

**Fig. 1. Broadband low repetition rate (BLR) electro-optic (EO) combs enabling efficient nonlinear photonics and high-resolution dual-comb spectroscopy. a-b**, Comparison of typical repetition rates (a), number of comb lines and repetition-rate tunability (b) among representative comb-generation technologies. The proposed BLR EO combs fill the near 1-GHz repetition-rate gap with more than 300 comb lines and a large relative repetition-rate tuning range, $\Delta \boldsymbol{f_{rep}/f_{rep}}$. The representative platforms include fiber mode-locked lasers (MLLs), integrated MLLs, bulk-LN and TFLN non-resonant EO (n-EO) combs, TFLN resonant EO (r-EO) combs and Kerr microcombs. **c**, Schematic of the wafer-scale TFLN BLR EO platform based on a recycling phase modulator (PM) with an ultra-low half-wave voltage ($V_\pi$) of 0.46 V, generating up to 337 comb lines. The broadband coherent spectrum is flattened by a Mach-Zehnder modulator (MZM) and compressed into a picosecond pulse train by a silicon nitride (SiN) chirped spiral Bragg grating (CSBG). **d**, Two representative proof-of-concept applications: pulse-pumped PPLN pumping and dual-comb spectroscopy. (i) The compressed pulse source is used for pulse-enhanced second-harmonic generation (SHG) and visible comb generation in a thin-film PPLN waveguide, yielding a 14.2-fold efficiency enhancement relative to continuous-wave pumping. (ii) Phase-locked dual EO combs are further used for acetylene spectroscopy with a 1.8 GHz sampling interval across a stitched 20 nm span. SG, signal generator; PD, photodetector; ADC, analogue-to-digital converter; DSP, digital signal processing.

In this paper, we fill the repetition-rate gap between bulk and integrated OFC technologies using a broadband low repetition-rate (BLR) EO comb, generating more than 300 comb lines with excellent repetition-rate tunability (Fig. 1c). Combining a wafer-scale die-stitching technology, optimized RF electrodes, and an optical recycling design, we effectively extend the on-chip EO modulation length to 13 cm, leading to an ultralow phase-modulation half-wave voltage ($V_\pi$) of 0.46 V at 810 MHz. An on-chip Mach–Zehnder modulator flattens the broadband coherent spectrum, and a low-loss SiN chirped spiral Bragg grating [42,43] compresses it into a Fourier-transform-limited pulse train with a record temporal compression ratio of 84. At low repetition rates, the higher pulse energy and high temporal-compression ratio translate into high-peak-power pulses while retaining a relatively long pulse duration, which substantially alleviates the temporal walk-off problem in pulse-pumped nonlinear optics. To prove this concept, we demonstrate pulse-enhanced second-harmonic generation (SHG) and visible-comb generation in a thin-film periodically poled lithium niobate (PPLN) waveguide. The relatively long pump duration preserves temporal overlap between the pump and second-harmonic fields over a longer interaction length despite group-velocity mismatch [44], leading to 14.2-fold SHG efficiency enhancement relative to CW pumping (Fig. 1d(i)). In the spectral domain, the dense and tunable lines in our BLR comb enable dual-comb spectroscopy with a high spectral resolution of 1.8 GHz and a broad sampling bandwidth of 261 GHz per acquisition, simultaneously (Fig. 1d(ii)). The center-wavelength tunability further allows continuous sliding-window measurements across a broad wavelength range, extending the overall spectral coverage to 20 nm.

# Results

## Broadband low-repetition-rate EO comb generation and pulse compression

As shown in Fig. 1c, to achieve a BLR EO comb, we developed an ultra-low $V_\pi$ phase modulator (PM) based on wafer-scale fabrication and die-stitching technology on the TFLN platform. By stitching five dies during the stepper photolithography process (Methods), we obtain a physical modulation length of 6.5 cm, which further doubles to an effective interaction length of 13 cm using an optical-recycling architecture [33]. Such a long electrode is useful only if the RF loss can remain reasonably low; we therefore use an optimized T-slot RF electrode with a 2400-nm thickness to reduce the microwave loss to 0.4 dB $cm^{-1}$ at 1 GHz (Supplementary Note 1). Fig. 2b shows the effective PM $V_\pi$ of the BLR EO comb at different frequencies inferred from the respective comb spectral span and the corresponding microwave drive power (Methods). The extracted response shows a periodicity of approximately 1.25 GHz, which arises mainly from the frequency-dependent microwave–optical velocity matching condition in the optical recycling structure [35]. At the periodic modulation-efficiency maxima of 0.81, 1.88 and 3.22 GHz, the extracted PM $V_\pi$ values are 0.46, 0.50 and 0.62 V. Since the optical recycling structure doubles the effective modulation length, these values correspond to the same numbers if in a push–pull MZM, and to $V_\pi L$ products of 2.99, 3.25 and 4.03 V·cm, respectively. As shown in Fig. 2a, driving at these frequencies with RF powers of 38.0, 37.8 and 37.5 dBm yields dense BLR EO combs with 337, 309 and 243 lines, respectively. In addition, we show the center-wavelength tunability by generating two BLR EO combs at various locations in the telecom band using two separate pump lasers (Fig. 2c).

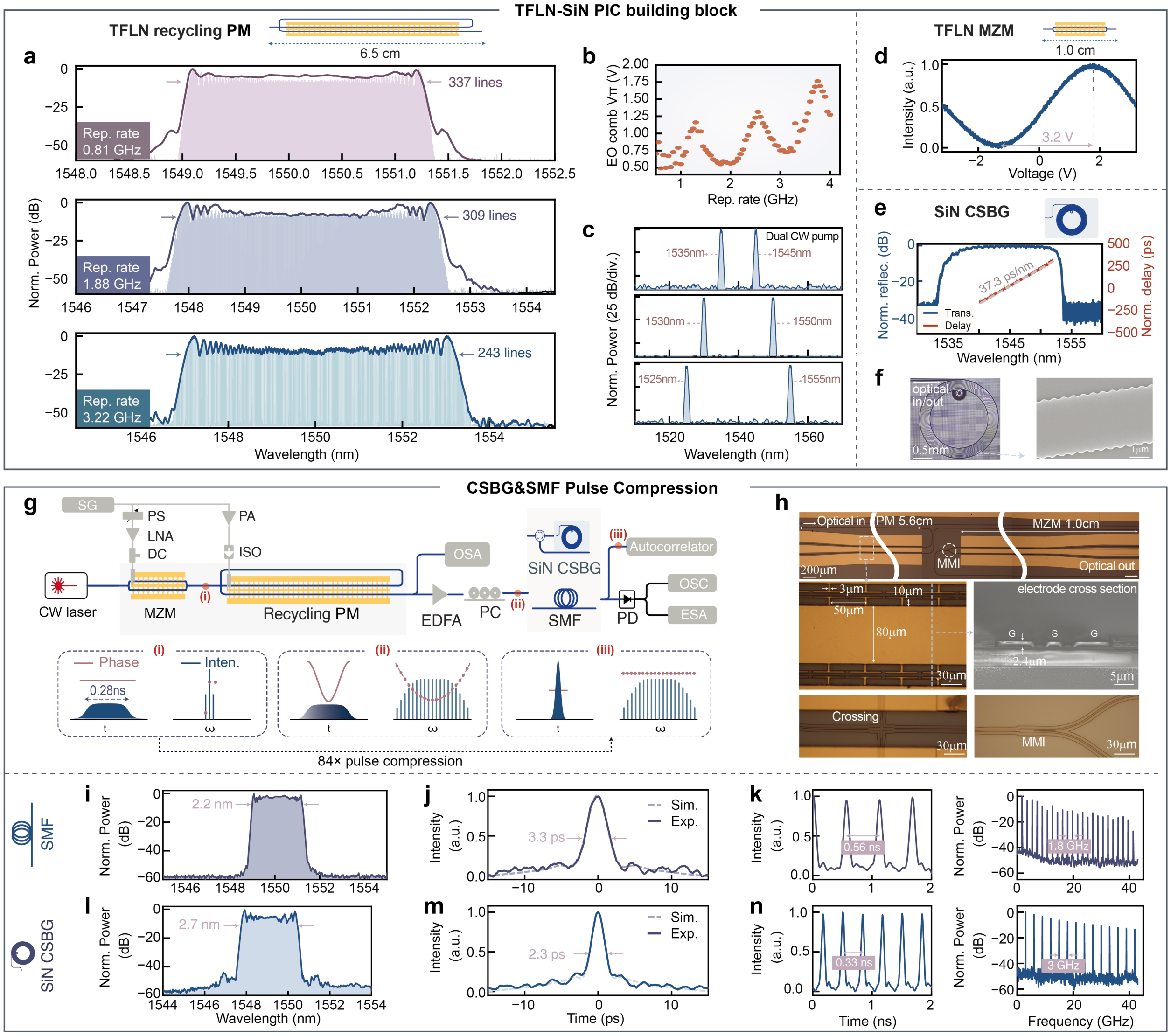

**Fig. 2. Broadband low-repetition-rate EO comb generation and pulse compression.** **a**, Optical frequency comb spectra generated at repetition rates of 0.81 GHz, 1.88 GHz and 3.22 GHz, producing 337, 309 and 243 comb lines, respectively. Measured spectra (solid curves) are overlaid with simulated envelopes (light shaded areas). **b**, Extracted phase-modulation half-wave voltage $V_{\pi}$ of the EO comb as a function of repetition rate. **c**, Generated EO comb spectra when pumped with two continuous-wave lasers at various wavelengths. **d**, Measured EO transfer function of the TFLN Mach-Zehnder modulator (MZM). **e**, Reflection and group-delay spectra of the SiN chirped spiral Bragg grating (CSBG). **f**, Optical micrograph and scanning electron micrograph (SEM) of the SiN CSBG. **g**, Experimental setup for pulse compression based on EO comb generation followed by dispersive elements. Insets illustrate the temporal and spectral evolution. **h**, Microscope images of the TFLN comb-generator chip and SEM image of the electrode cross-section. **i-k**, Pulse-compression results based on single-mode fiber (SMF), including the generated optical spectrum (i), temporal-domain autocorrelation trace (j), pulse train and electrical spectrum (k). **l–n**, Corresponding pulse-compression results based on SiN-CSBG. PM, phase modulator; CW, continuous wave; EDFA, erbium-doped fiber amplifier; PC, polarization controller; PD, photodetector; OSC, oscilloscope; ESA, electrical spectrum analyzer; OSA, optical spectrum analyzer.

To compress the BLR EO comb into Fourier-transform-limited pulses, we implement a time-lens cascade comprising monolithically integrated ultralow-$V_{\pi}$ PM and MZM, followed by a dispersive element [45] (Fig. 2g and Supplementary Note 2). Briefly, input CW laser light is first temporally shaped by the MZM (panel (i) of Fig. 2g). The recycling PM then generates a highly chirped EO comb (ii), which is finally compressed into a short pulse train through appropriate dispersion compensation (iii). Since the MZM needs only a modest modulation depth to flatten the PM-generated sideband envelope, we use a compact 1-cm TFLN MZM with a measured $V_{\pi}$ of 3.2 V at 100 kHz (Fig. 2d). The dispersion required for Fourier-limited compression scales inversely with the repetition rate, so the lower repetition rates used here need much larger accumulated dispersion than that in earlier works [45]. We first provide the required dispersion using 5 km of standard single-mode fiber (SMF). After propagation through the SMF, a 1.8-GHz comb spanning 2.2 nm (Fig. 2i) is compressed from 280 ps to 3.3 ps (Fig. 2j), yielding a record-high temporal compression ratio of 84, in agreement with the simulation. The measured temporal waveform and RF spectrum confirm the expected 1.8 GHz repetition rate and line spacing, respectively (Fig. 2k).

To achieve the required dispersion in a more compact form, we then use an on-chip silicon nitride (SiN) chirped spiral Bragg grating (CSBG). The chirped Bragg period provides wavelength-dependent group delay, while the ultralow-loss spiral geometry accommodates a long optical path within a small chip area [42,43]. The measured response of a 7.4-cm spiral grating, with a footprint of $1.6 \times 1.6$ $mm^2$, gives a group-delay slope of 37.3 ps $nm^{-1}$ over a 15-nm optical bandwidth, as shown in Fig. 2e-f. Using the CSBG, we compress a 3-GHz BLR comb spanning 2.7 nm (Fig. 2l) from 165 ps to 2.3 ps (Fig. 2m), yielding a temporal compression ratio of 72. The RF spectrum and waveform confirm the expected 3 GHz line spacing (Fig. 2n).

For a Fourier-transform-limited pulse train, the pulse duration scales inversely with optical bandwidth, whereas the pulse period is determined by the comb repetition rate. As a result, the temporal compression ratio increases approximately with the number of comb lines [45]. The large number of mutually coherent lines in the BLR EO comb thereby enables the record-high temporal compression ratio. Combined with the high pulse energy provided by the low repetition rate (Supplementary Note 3), this strong compression produces high-peak-power picosecond pulses. These pulses are ideal pump sources for efficient nonlinear photonic processes, as they retain sufficient duration to alleviate temporal walk-off between pump and signal fields. In parallel, the broad optical bandwidth, dense spectral sampling and tunable repetition rate of our BLR comb provide ideal light sources for high-resolution spectroscopy with wide spectral coverage. To demonstrate these prospects in both temporal and spectral domains, we next apply the BLR combs to two representative proof-of-concept applications: efficient pulse-pumped SHG in PPLN and high-resolution dual-comb spectroscopy of acetylene.

## High-efficiency pulse-pumped SHG and visible comb generation

The first application demonstration leverages the temporal characteristics of the compressed BLR EO comb for enhancement of SHG and visible comb generation in a thin-film PPLN waveguide (Fig. 3). The PPLN waveguides [46,47] are designed for a quasi-phase-matched (QPM) $\chi^2$ interaction that can convert telecom-band pump light near 1,541 nm into near-visible light at ~ 770 nm (purple curve in Fig. 3b). In the undepleted-pump regime, the SHG efficiency ($P_{\text{SHG}}/P_{\text{pump}}$) linearly scales with the instantaneous pump power, motivating two complementary routes toward efficient conversion. One route uses CW pumping in a high-$Q$ PPLN cavity, where resonant field build-up can yield high SHG efficiencies [48]. However, this approach requires precise alignment between the pump wavelength and second-harmonic resonances, resulting in narrow spectral acceptance and tight fabrication and thermal-tuning tolerances.

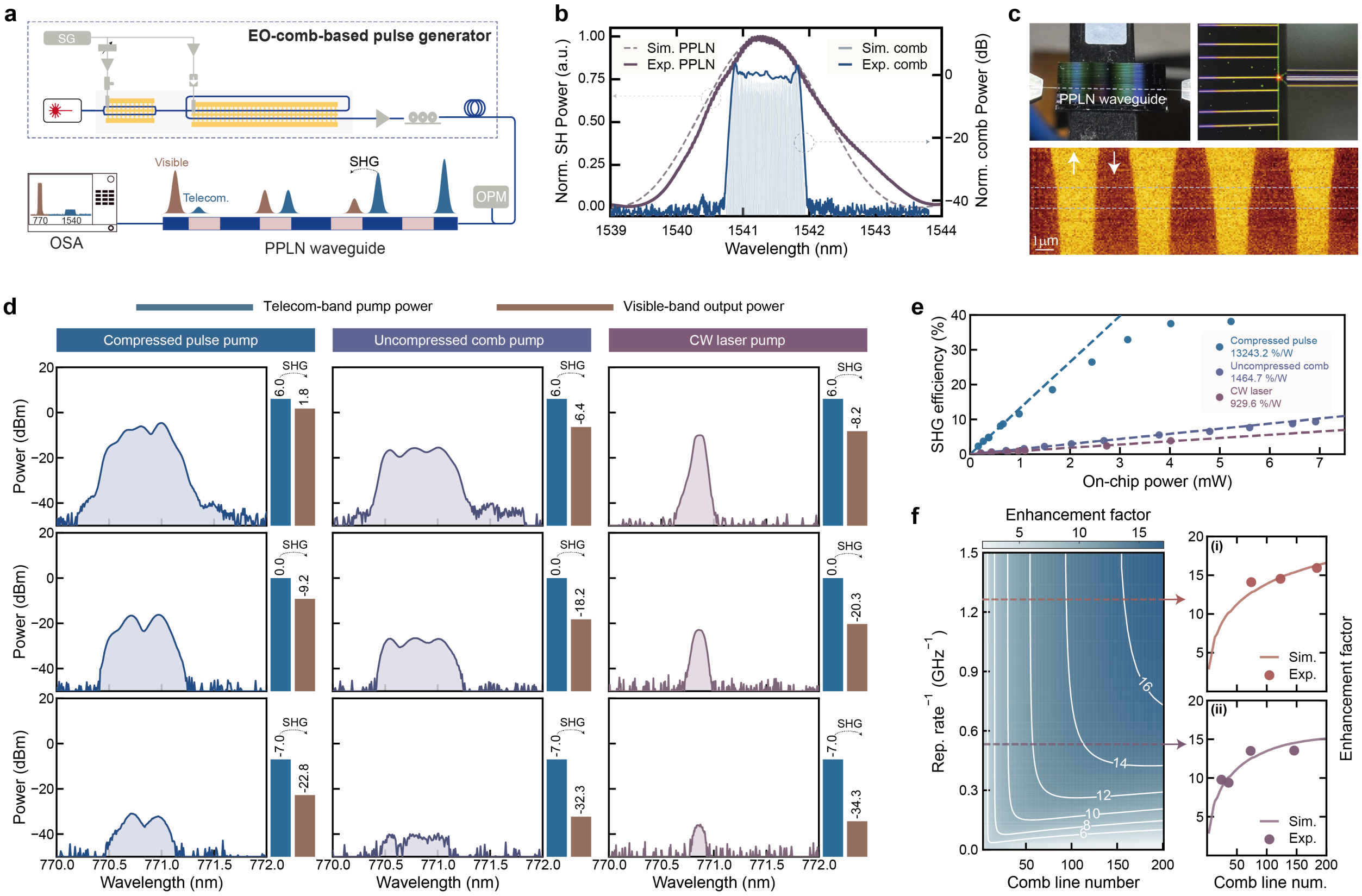

**Fig. 3. High-efficiency pulse-pumped second-harmonic generation (SHG) in a periodically poled lithium niobate (PPLN) waveguide.** **a**, Experimental setup for pulse-enhanced SHG. **b**, Measured and simulated PPLN SHG responses (purple, with a quasi-phase-matching bandwidth of ~ 2.1 nm) overlaid with the measured and simulated pump EO-comb spectrum (blue). **c**, Microscope (top) and piezoresponse-force-microscopy (bottom) images of the PPLN waveguide. **d**, SHG spectra in the near-visible band generated by pumping the same PPLN waveguide using compressed pulse (left), uncompressed comb (middle) and continuous-wave (CW) laser (right) at various input telecom-band pump powers. The blue and brown bars indicate the telecom-band pump power and the visible-band SHG output power, respectively, both in dBm. **e**, Small-signal SHG efficiencies versus calibrated on-chip telecom-band pump power for the three pumping conditions, which are fitted to normalized SHG efficiencies of 13,243.2% $W^{-1}$ for compressed-pulse pumping, 1,464.7% $W^{-1}$ for uncompressed-comb pumping and 929.6% $W^{-1}$ for CW pumping. **f,** Simulated enhancement factor as a function of repetition rate and number of comb lines. Detailed comparisons between simulation and experiment at 0.8 GHz and 1.8 GHz are shown in the two right insets. OSA, optical spectrum analyzer; OPM, optical power meter.

The alternative is pulsed pumping of a PPLN waveguide, which concentrates energy temporally and avoids cavity locking while accommodating a broader pump spectrum. Efficient pulse-pumped SHG requires both high peak power and sufficient pulse duration to preserve temporal overlap between the pump and second harmonic throughout the interaction length [44]. As a result, while femtosecond pulses generated from high-repetition-rate combs can support high peak power [33], they are accompanied by short walk-off lengths that quickly cap the overall conversion efficiency. The BLR EO comb addresses these competing requirements by combining high peak power and relatively longer pulses. It also naturally converts the telecom-band BLR EO comb into a near-visible comb, laying the groundwork for precision spectroscopy of visible atomic and molecular transitions [49].

We tune the center wavelength of the BLR comb so that the pump spectrum nearly fills the ~2.1-nm QPM acceptance bandwidth (Fig. 3b), and launch the compressed pulse train into the PPLN waveguide, as schematically shown in Fig. 3a. Figure 3c shows camera and microscope images of the PPLN waveguides, with red-ish SHG light generated at the output waveguide facet, as well as piezoresponse-force microscope image showing uniform periodic ferroelectric domain inversion. We observe dramatically enhanced SHG efficiency in this bandwidth-matched compressed-pulse pumping case, compared with those pumped by an uncompressed comb or a CW laser at comparable on-chip powers (Fig. 3d). The normalized SHG efficiencies, i.e. $P_{\mathrm{SHG}}/P^2_{\mathrm{pump}}$, in the small-signal regime are 13,243.2% $W^{-1}$, 1,464.7% $W^{-1}$ and 929.6% $W^{-1}$, respectively, corresponding to a 14.2-fold enhancement of compressed-pulse pumping over CW (Fig. 3e). We developed a frequency-domain model that computes the SHG output by coherently summing the fields generated by all comb-line pairs (Supplementary Note 5). The resulting map (Fig. 3f) shows that merely increasing the comb-line number or reducing the repetition rates by themselves do not effectively enhance the SHG process, whereas our BLR EO combs, with both large numbers of comb lines and low repetition rates, ensure the best utilization of the approximately 2.1-nm QPM acceptance window. The horizontal cuts at 0.8 and 1.8 GHz (dashed lines) are further plotted in the insets of Fig. 3f, which agree well with the corresponding measurement results (dots), confirming the validity of our model.

## Broadband high-resolution dual-comb spectroscopy of acetylene

We next leverage the tunable repetition rates of the BLR-EO combs to demonstrate high-resolution dual-comb spectroscopy for acetylene ($C_2H_2$) sensing over a broad spectral range (Methods). As shown in Fig. 4a, the two combs are combined before being split into the sample and reference paths. This configuration makes comb fluctuations common to both paths, allowing them to be largely removed through reference normalization. Upon photodetection, the two combs interfere to generate an RF comb, with each beat note corresponding to an optical sampling point. Comparing the sample and reference RF spectra finally enables real-time reconstruction of the absorption spectrum. Both combs are integrated on a single TFLN chip and a four-channel fiber array couples the chip to input/output fibers (Fig. 4b).

The low repetition rate here sets an optical sampling interval of 1.8 GHz, which is sufficient to resolve typical gas absorption lines with high resolution, as the measured optical spectrum in Fig. 4c shows after the comb passes through an acetylene gas cell. Meanwhile, the comb supports a relatively broad measurement window of about 261 GHz (2.1 nm) for a single acquisition. With a repetition-rate offset of 1 kHz between the two combs and about 150 resolved teeth, this window maps to an RF span of about 150 kHz near the 80 MHz acousto-optic shift after photodetection (Fig. 4d). As a result, the system only requires low-bandwidth photodetectors, digitizer, and signal processors to record and analyze the beat spectra, which is highly appealing in practical applications. To demonstrate this prospect, we perform real-time reconstruction of the optical transmittance through tooth-by-tooth normalization of the two RF power spectra, followed by the square root of their ratio (Supplementary Note 6).

To further extend the measurement bandwidth, we leverage the center-wavelength tunability of the BLR EO combs to perform multiple acquisitions with pump wavelength tuned in steps of 2 nm (Fig. 4c). The stitched full spectrum spans from 1520 to 1540 nm and contains about $1.4 \times 10^3$ distinguishable optical sampling points (Fig. 4e). The absorption lines marked in Fig. 4e with dark shades correspond to the features labeled on the RF combs in Fig. 4d. Across the 20-nm measurement range, the measured transmittance matches well with the HITRAN-based reference, with absolute residuals below 0.2 and a root-mean-square error of 0.04. In the future, simultaneous 20.8 GHz and 800 MHz modulation of the EO comb could potentially replace the wavelength-sweep laser, preserving an an approximately 8-nm optical envelope while filling it with 800-MHz-spaced lines in one acquisition (Supplementary Note 7).

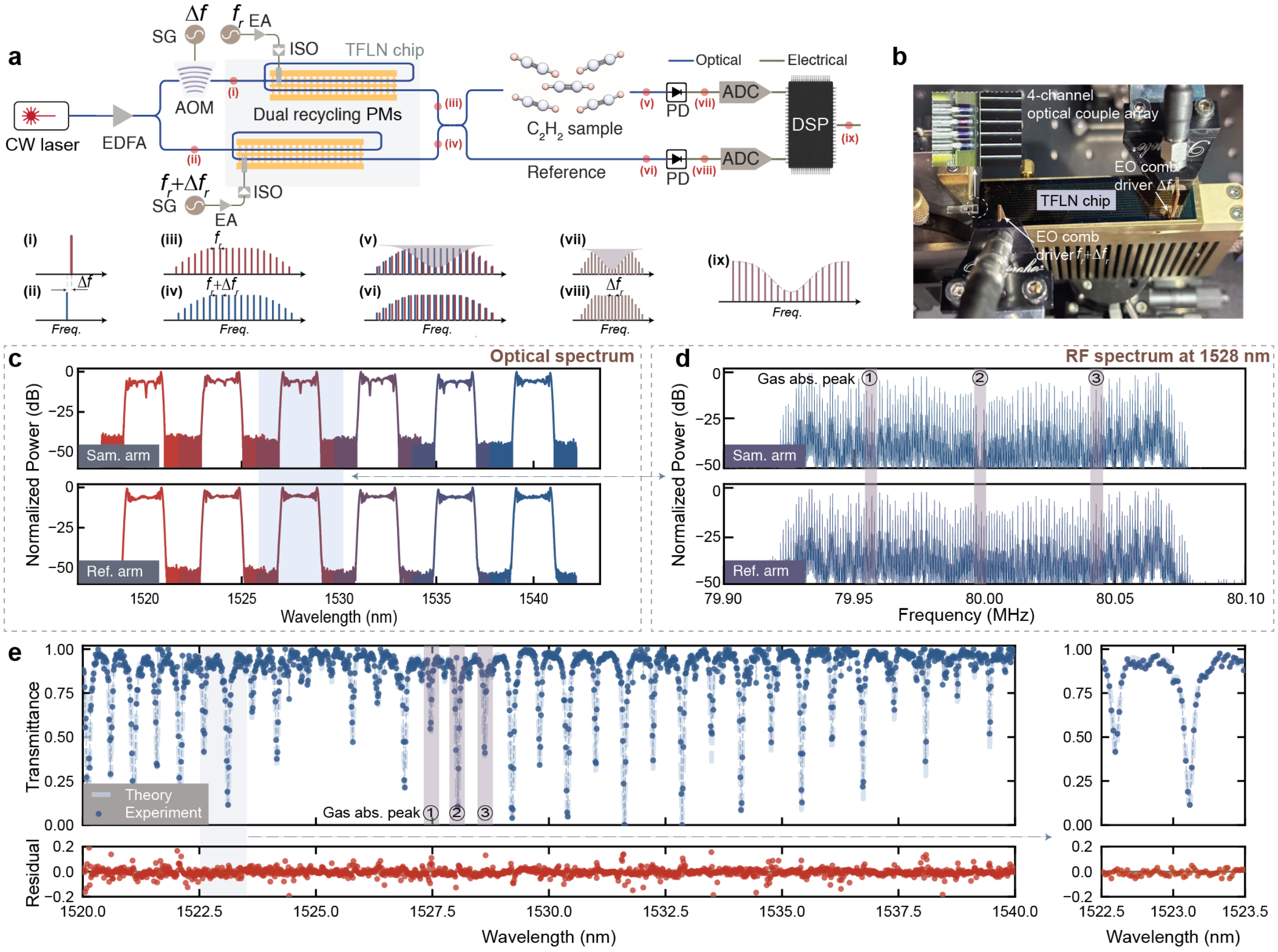

**Fig. 4. Dual-comb $C_2H_2$ spectroscopy.** **a**, Schematic of the dual-comb spectroscopy system based on two BLR EO combs integrated on a single TFLN chip, driven by phase-locked microwave sources. **b**, Photograph of the TFLN chip with a four-channel fiber array and electrical probes. **c**, Optical spectra after passing through the sample and reference arms, at various pump wavelengths. **d**, RF spectra obtained from Fourier transform of the waveforms at the sample and reference photodetectors. **e**, Reconstructed $C_2H_2$ transmittance spectrum in comparison with a HITRAN-based reference, with zoom-in view near 1523 nm in the right column. Bottom panels show the residuals between measured and reference transmittances. CW, continuous wave; SG, signal generator; EDFA, erbium-doped fiber amplifier; EA, electrical amplifier; ISO, RF isolator; PD, photodetector; ADC, analog-to-digital converter; DSP, digital signal processing.

## Discussions

We have demonstrated broadband EO combs with more than 300 lines in the 1-GHz repetition-rate regime, bridging a previously underexplored gap between bulk and integrated optical frequency combs. This is achieved through a combination of wafer-scale die-stitched TFLN fabrication, low-loss optical and RF waveguides, extending the EO interaction length to 13 cm without an optical resonator. The long interaction length gives rise to a record-low $V_\pi$ of about 0.5 V and the largest comb-line counts among representative TFLN EO combs (Table 1). The resonator-free architecture provides important robustness against fabrication variation and against wavelength and repetition-rate detuning that are inevitable in practical use.

We showed that operation in this low-repetition-rate regime provides distinct temporal and spectral advantages. At a fixed average power, the lower repetition rate increases the energy per pulse, while the large number of comb lines translates into a record-high compression ratio of 84 among all EO-comb-based pulse generators (Table 2). When normalized by the average power, the measured pulse energy of 0.56 nJ $W^{-1}$ and peak power of 168 are also competitive across different comb generation platforms (Table 2). Importantly, these are achieved together with wide repetition-rate and optical carrier wavelength tuning ranges, distinguishing our scheme from other chip-scale pulse-generation technologies.

**Table 1. Representative performance comparison of non-resonant TFLN EO comb generators**

| Work | Comb lines | PM $V_\pi$ (V) | PM count | RF power (dBm) | Repetition rate (GHz) | Fabrication method |
|---|---|---|---|---|---|---|
| Yu et al. [33] | 91 | 2.24 | 1 | 38 | 10.075 | EBL |
| Zhang et al. [35] | 47 | 1.89 | 1 | 28 | 25 | Photolithography |
| Chen et al. [50] | 45 | 4.50 | 1 | 36.2 | 18 | EBL |
| Lee et al. [51] | 140 | 1.16 | 2 | 35.5 | 32 | EBL |
| Wang et al. [40] | 148 | 1.73 | 3 | 42.2 | 25 | Photolithography |
| Li et al. [52] | 27 | 3.74 | 3 | 33.8 | 25 | Photolithography |
| Gao et al. [37] | 128 | 1.24 | 1 | 37 | 25 | EBL |
| Ren et al. [36] | 127 | 1.7 | 2 | 37.6 | 30.7 | EBL |
| **BLR EO comb This work** | **337** | **0.46** | **1** | **38** | **0.81** | **Photolithography** |
| | **309** | **0.50** | | **37.8** | **1.88** | |
| | **243** | **0.62** | | **37.5** | **3.22** | |

EO-comb $V\pi$ is estimated from the total RF drive power and the number of comb lines. EBL, electron-beam lithography. PM, phase modulator.

**Table 2. Chip-scale pulse-generation performance**

| Technical scheme | Photonic platform | Comp. ratio | Duration (ps) | Norm. Energy (nJ/W) | Norm. Peak power | Rep. rate tunability | Wavelength tunability |
|---|---|---|---|---|---|---|---|
| Passive MLL [53] | SiN | N/A | 8 | 0.33 | 42 | Low | Low |
| Active MLL [54] | TFLN | N/A | 4.8 | 0.10 | 21 | Medium | Low |
| Passive MLL[17] | SiN | N/A | 0.147 | 5.70 | 39000 | Low | Low |
| EO comb [33] | TFLN | 32 | 0.532 | 0.033 | 62 | High | High |
| EO comb [36] | TFLN | 70 | 0.23 | 0.033 | 142 | High | High |
| **BLR EO comb This work** | **TFLN** | **84** | **3.3** | **0.56** | **168** | **High** | **High** |
| | | **72** | **2.3** | **0.33** | **145** | | |

The pulse energy and peak power were evaluated after normalization to the same average optical power.

Looking ahead, the ability to independently tune repetition rate and optical carrier wavelength can benefit a wide range of applications beyond the two demonstrations presented here. Such tunability addresses a general requirement rather than application-specific needs, as it allows the temporal and spectral scales of the comb to be tailored to the system it interacts with, from atomic and molecular transitions to nonlinear cavities. For example, in synchronously pumped cavity systems, the pulse repetition rate and center wavelength must be simultaneously matched to the free-spectral range and resonance wavelength of the cavity, respectively [4,19,55]. In the future, the dispersive element can potentially be integrated on the low-loss TFLN platform – although low-repetition-rate combs require larger dispersion, this requirement is relaxed as the modulation index increases in the BLR comb case. Together with TFLN's rich nonlinear optical functionalities, the low-repetition-rate EO-comb generator could potentially be monolithically integrated with dispersion-matched pulse compressors and cavity-based nonlinear generators, enabling complete synchronously pumped nonlinear systems on a single TFLN chip. Such integration would turn the BLR EO comb from a stand-alone light source into a versatile building block for compact nonlinear, quantum and metrological photonic systems.

## Methods

### Device fabrication

The thin-film lithium niobate (TFLN) electro-optic (EO) comb chips were fabricated on a commercial x-cut lithium-niobate-on-insulator (LNOI) wafer using a wafer-scale process adapted from our established TFLN photonic-circuit fabrication flows [56]. A silicon dioxide hard mask was deposited by plasma-enhanced chemical vapor deposition. The optical waveguides and passive routing structures were defined by ultraviolet stepper lithography. Waveguides extending across multiple stepper exposure fields were patterned by programming adjacent fields with a slight overlap at their boundaries. The ASML stepper provided a field-to-field overlay accuracy of $\pm 100$ nm ($3\sigma$), corresponding to only 5% of the 2-µm waveguide width and thereby limiting lateral offsets at the stitching boundaries. No visible cracks or discontinuities were observed at these boundaries. Comparing the optical losses of equal-length waveguides fabricated within a single field and across multiple stitched fields showed no measurable excess loss attributable to field stitching. The exposed waveguide patterns were first transferred into the oxide mask by fluorine-based dry etching and then into the lithium-niobate layer by Ar-based inductively coupled plasma reactive-ion etching. The etching process defined ridge waveguides while leaving a shallow slab for electrode integration. After hard-mask removal and cladding deposition, the traveling-wave electrodes and probe pads were formed by second and third photolithography steps, followed by metal evaporation and lift-off. The chips were cleaved for end-fire coupling and measured with TE-polarized light.

The recycling phase modulator (PM) uses a folded optical path and traveling-wave slot electrodes to increase the effective EO interaction (Supplementary Note 1). The optical input and output were coupled through lensed fibers. Coupling and routing losses were calibrated using reference structures and through-chip transmission. The TFLN reference process used for this manuscript gives a typical edge-coupling loss of 4–5 dB per facet and a routing loss ~ 0.4 dB $cm^{-1}$ for comparable waveguide designs; the values used for power normalization were taken from the measured devices in each experiment.

The periodically poled lithium niobate (PPLN) waveguides used for SHG were fabricated on MgO-doped x-cut LNOI. Poling electrodes were first patterned in the nonlinear interaction region by aligned lithography, metal deposition and lift-off. Periodic domain inversion was produced by high-voltage poling pulses, after which the temporary electrodes were removed. The ridge waveguides were then defined by a second aligned lithography step and Ar-based inductively coupled plasma reactive-ion etching, followed by silica cladding deposition. The waveguides used first-order quasi-phase matching near the telecom pump wavelength. Representative design parameters of the PPLN include a 600-nm lithium-niobate film, a 250-nm etch depth, a waveguide width ~ 1 μm and a poling period of 4.3 μm. The exact on-chip powers reported below were corrected using the measured coupling losses of the tested PPLN chip.

## BLR EO comb component characterization

The building-block characterization in Fig. 2a-f covers the TFLN recycling PM, the MZM and the SiN CSBG. For pure phase-modulation comb measurements, a continuous-wave telecom laser was coupled into the TFLN chip with TE polarization. A sinusoidal microwave tone at the desired repetition rate was amplified by a power amplifier (Talent Microwave TLPA0.5G6G) and applied to the traveling-wave electrode through an RF probe; the far end of the microwave line was terminated with a matched 50 Ω load. For the 0.81 GHz high-line-count operating point, the calibrated microwave power delivered to the chip was 38 dBm. The generated optical comb spectra were recorded with an optical spectrum analyzer (Yokogawa AQ6370D) and compared with simulated pure-phase-modulation spectra; comb-line counts used the 10 dB spectral threshold and counting convention as Fig. 2a. The effective comb half-wave voltage was extracted from the measured optical spectrum (see Supplementary Note 2).

The delivered RF power was calibrated by measuring the transmission coefficients of the RF link, comprising the power amplifier and RF isolator, using a vector network analyzer; a 20 dB attenuator was inserted during calibration and then de-embedded together with cable and connector losses. The TFLN MZM used for comb flattening and pulse shaping was characterized by sweeping the applied voltage while monitoring the optical output power. The half-wave voltage was obtained from the voltage difference between adjacent transmission extrema. The transfer curve in Fig. 2d gives a $V_{\pi}$ of 3.2 V at 100 kHz. The SiN CSBG was characterized independently by measuring its reflection and group-delay response with an optical vector analyzer and fiber polarization control. The measured group-delay slope of 37.3 ps $nm^{-1}$ across the useful reflection band was then used to select the operating wavelength for on-chip pulse compression.

## Pulse compression and measurements

A CW telecom laser (Santec TSL-570) was first sent through the TFLN MZM for intensity shaping and then through the recycling PM for spectral broadening. The microwave drive from a signal generator (R&S SMA100B) was split into two paths. One path was phase-shifted, amplified using a low-noise amplifier, and applied to the Mach–Zehnder modulator, where a DC bias was combined with the RF signal through a bias tee (SHF BT65R-B) to set the operating point at quadrature. The other path was amplified using an RF power amplifier, with an RF isolator inserted to suppress RF back-reflections. After EO-comb generation, the optical power was amplified using an EDFA. A polarization controller was used to adjust the input polarization state before the dispersive element. For fiber-based pulse compression, the amplified comb was sent through a 5-km-long SMF. For on-chip pulse compression, the comb was reflected by the SiN CSBG and separated using an optical circulator. The output was characterized using the optical spectrum analyzer and an autocorrelator (PulseCheck NX 150). The optical signal was converted into the electrical domain using a photodetector and then recorded with an oscilloscope (R&S RTP134B, 13 GHz) and an electrical spectrum analyzer (R&S FSV3044, 44 GHz).

The target dispersion was estimated from the repetition rate and the number of coherently compressed comb lines (Supplementary Note 2). For a sinusoidal temporal phase $\varphi(t) = \beta\cos(\Omega t)$, where $\Omega = 2\pi f_{\mathrm{rep}}$, expansion around a phase maximum gives $\phi_{PM}(t) \approx \beta - \beta \cdot \frac{\Omega^2 t^2}{2}$, corresponding to a local chirp magnitude of $\beta\Omega^2$. Approximating the modulation index as $\beta \approx N/2$, where N is the number of coherently compressed comb lines, yields an equivalent group-delay dispersion of $\Phi_2 \approx 1/(\beta\Omega^2) \approx 2/\left[N\left(2\pi f_{\text{rep}}\right)^2\right]$. This relation was used to determine the target group-delay dispersion for pulse compression.

## Pulse-pumped SHG through a PPLN waveguide

The experimental setup for pulse-pumped SHG in the PPLN waveguide is shown in Fig. 3a. The compressed EO-comb pulse train was generated by the same method as above, amplified, and coupled into the PPLN waveguide with TE polarization. The generated visible-band second-harmonic signal and the residual telecom-band pump were collected at the output and measured using the optical spectrum analyzer and optical power meters. The SHG efficiency was measured in the same PPLN waveguide under compressed-pulse, uncompressed comb, and continuous-wave pumping conditions to enable a direct comparison.

The QPM response of the PPLN waveguide, plotted in Fig. 3b, was measured separately by scanning a low-power CW telecom pump across the phase-matching bandwidth while recording the generated SHG power near 770 nm. The wavelength-scanned SHG response was compared with a simulated QPM spectrum based on the PPLN waveguide geometry and poling period (see Supplementary Note 4). The normalized compressed-comb pump spectrum was overlaid on the same wavelength axis to verify that the EO comb bandwidth was contained within the useful PPLN acceptance bandwidth. All pump and SHG powers used in the efficiency fits were converted to on-chip powers before comparison. The telecom-band fiber-to-chip and chip-to-fiber losses were measured to be around 6 dB for the tested coupling direction, and the visible-band chip-to-fiber collection loss was measured to be around 9 dB. Only data with an absolute conversion below 5% were included in the undepleted small-signal fit (see Supplementary Note 4).

## Dual-comb spectroscopy of $C_2H_2$

The experimental setup for dual-comb spectroscopy of $C_2H_2$ is shown in Fig. 4a. A continuous-wave telecom laser was amplified and split into two optical paths. One path was frequency-shifted by an acousto-optic modulator. The two paths then drove two BLR EO comb generators on the same TFLN chip. The modulators were driven by two microwave sources phase-locked to a common RF reference and operating at slightly different repetition rates $f_{\text{rep}}$ and $f_{\text{rep}} + \Delta f$, with $f_{\text{rep}} = 1.8\,\text{GHz}$ and $\Delta f = 1\,\text{kHz}$, in the measurements. Electrical amplifiers and RF isolators delivered the microwave drive to each modulator while suppressing back-reflection. The two EO combs were combined before the sample and reference detection paths. In the sample path, the combined combs passed through the $C_2H_2$ gas cell before photodetection. In the reference path, the combined combs were sent directly to the photodetector. The photodetector outputs were digitized with synchronized acquisition by an oscilloscope (Rohde & Schwarz MXO58C).

Individual RF teeth were identified at frequencies $\Delta f + nf_r$ and mapped to optical comb indices using the calibrated pump wavelength, repetition rate, and pump-tuning step. For each pump setting, the sample and reference RF powers were normalized tooth by tooth after removing the optical power fluctuation. Because the two optical combs both pass through the gas cell before heterodyne beating in the sample arm, the RF beat power scales with the square of the optical intensity transmittance (see Supplementary Note 6). Spectra acquired at successive pump wavelengths were stitched using the $2\,\text{nm}$ tuning step, baseline-normalized, and compared with a HITRAN-based $C_2H_2$ calculation sampled on the same optical grid. Residuals were calculated as the measured transmittance minus the reference transmittance. The total distinguishable point count across the stitched operating band was calculated from the optical-frequency span divided by the $1.8$ GHz comb spacing, giving approximately $1.4 \times 10^3$ points over 1520–1540 nm.

Broadband OFCs with fine spectral sampling can be generated by driving the modulator with two RF tones at different frequencies. The high-frequency modulation broadens the optical spectrum, while the low-frequency modulation fills the spectral gaps between adjacent high-frequency comb lines. In a separate feasibility measurement, this dual-frequency drive produced more than 1,000 inferred comb lines, providing dense optical sampling for gas-sensing applications (see Supplementary Note 7).

## Acknowledgments

This work is supported by the National Natural Science Foundation of China (62525507, C.W.), Research Grants Council, University Grants Committee (STG3/E-104/25-N, C.W., C.W., CityU 11213125, C.W., C7143-25Y, C.W. & C.X., STG3/E-704/23-N, C.W. & C.X., C5078-24G, C.W., and JRFS2526-1S01, H.F.), Innovation and Technology Fund (ITS/356/24), Croucher Foundation (9509005, C.W.), City University of Hong Kong (9610682, C.W.), and Department of Science and Technology of Guangdong Province (Guangdong and Hong Kong Universities '1+1+1' Joint Research Collaboration Scheme, H.F.) The authors thank Rohde & Schwarz for lending the oscilloscope and signal generators used for the dual-comb spectroscopy experiments, and B. Duan for helpful discussions. The authors acknowledge C. F. Yeung, S. Y. Lao, C. W. Lai and L. Ho at the Nanosystem Fabrication Facility (NFF), Hong Kong University of Science and Technology, for technical support with stepper lithography and PECVD processing.

## Author contributions

X.X. and C.W. conceived the idea, in discussion with C.X. X.X. proposed the system architecture with input from H.C.L. and designed the EO-comb device with assistance from Y.Z., Y.W. and K.Z. Z.C., Y.W., H.F. and W.S. fabricated the EO-comb chip. H.C.L. fabricated the PPLN chip. Z.G. fabricated the SiN CSBG chip under the guidance of C.X. X.X. and Z.L. carried out the comb generation experiments and analyzed the data, with assistance from Y.C., Y.S.T., Y.T.T. and H.Y.L. X.X. and Z.L. wrote the manuscript with contributions from all authors. C.W. supervised the project.

## Competing interests

Z.C., Y.C., K.Z., H.F. and C.W. are involved in developing lithium niobate technologies at RhinoptiX Technology Ltd. The remaining authors declare no competing interests.

## Data availability

The data that supports the plots within this paper and other findings of this study are available from the corresponding authors upon reasonable request.

## Code availability

The codes that support the findings of this study are available from the corresponding authors upon reasonable request.

Supplementary information for

# Broadband Low-Repetition-Rate Electro-Optic Combs in Thin-Film Lithium Niobate

Xiangzhi Xie[1,5,*], Zeyu Luo[1,5], Haochuan Li[1], Zhaoting Geng[2], Yifan Wu[1], Zhaoxi Chen[1,3], Yuansong Zeng[1], Yikun Chen[1], Yuansheng Tao[1], Yitian Tong[2], Huaying Liu[1], Ke Zhang[3], Wenzhao Sun[4], Hanke Feng[1], Chao Xiang[2], and Cheng Wang[1,*]

[1] *Department of Electrical Engineering & State Key Laboratory of Terahertz and Millimeter Waves, City University of Hong Kong, Kowloon, Hong Kong, China*

[2] *Department of Electrical and Computer Engineering and State Key Laboratory of Optical Quantum Materials, The University of Hong Kong, Hong Kong, China*

[3] *Rhinoptix Technology Limited, 1 Aicheng Street, Yuhang District, Hangzhou, China.*

[4] *City University of Hong Kong (Dongguan), Dongguan 523808, Guangdong, China*

[5] *The authors contributed equally to this work*

*Corresponding author e-mail address: XZ.Xie@cityu.edu.hk; cwang257@cityu.edu.hk

## Supplementary Note 1. Low-loss T-slot RF electrode

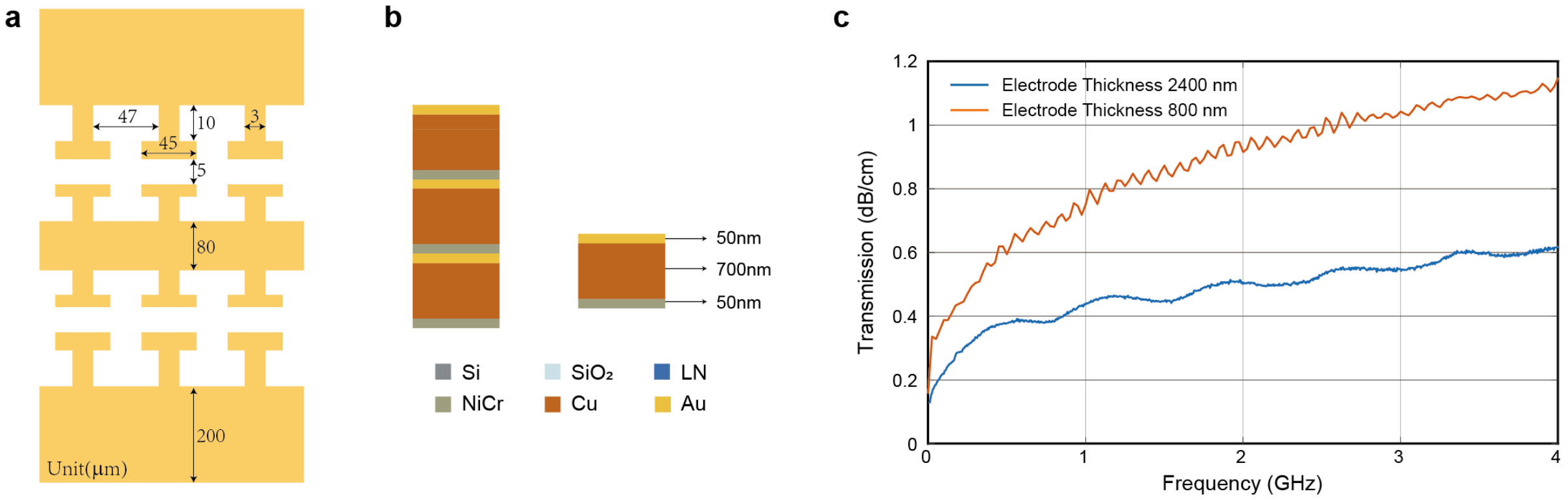

**Supplementary Fig. 1 | Low-loss T-slot RF electrode.** **a**, Geometry of the T-slot electrode; dimensions are in micrometres. **b**, Metal stacks for electrodes with total thicknesses of 800 and 2,400 nm. **c**, Measured RF transmission loss of the 800- and 2,400-nm-thick electrodes from 100 kHz to 4 GHz.

The T-slot RF electrode is used to reduce RF attenuation in the low-gigahertz drive range while maintaining the modulation field near the lithium niobate waveguide. This note focuses on conductor loss in the measured low-frequency range rather than on a broadband electro-optic (EO) bandwidth. Microstructured electrode engineering has previously been used in TFLN modulators to balance RF loss, impedance and velocity matching [1], but here the measured comparison isolates the effect of increasing the metal thickness.

The electrode structure and the metal stack are shown in Supplementary Fig. 1a-b, respectively. The bottom NiCr layer promotes adhesion to the device surface and supports lift-off patterning. The Cu layer carries most of the RF current because of its low resistivity; increasing its thickness therefore reduces ohmic loss. The Au cap limits Cu oxidation and provides a stable surface for RF probing and electrical contacting. The thin adhesion and capping layers contribute only a small fraction of the conductor cross-section.

Supplementary Fig. 1c shows that the 2,400-nm electrode has lower transmission loss than the 800-nm electrode across 100 kHz–4 GHz. At 1 GHz, the difference is approximately 0.4 dB $cm^{-1}$ and remains evident at 4 GHz.

## Supplementary Note 2. Theory and simulation of EO-comb generation and pulse formation

In an EO time-lens system, pulse generation from a continuous-wave (CW) input can be understood as temporal focusing. The modulator first imposes a nearly linear frequency chirp within a selected temporal aperture, mapping different temporal slices of the CW field to different optical frequencies. A dispersive element then provides the corresponding frequency-dependent group delay. When this delay is matched with the time lens chirp, frequency components originating from different temporal slices are refocused into a narrow temporal window, producing a compressed optical pulse [2], as illustrated in Supplementary Fig. 2. The MZM defines a temporal aperture within each microwave cycle (Supplementary Fig. 2a(i)). The sinusoidally driven

PM imposes a phase that is locally quadratic near a microwave-cycle extremum (Supplementary Fig. 2a(ii)). In this region, the instantaneous optical frequency varies approximately linearly with time, giving the required time-lens chirp. By setting the MZM at quadrature bias, modulation index and RF phase relative to the PM, transmission is confined mainly to the portion of the microwave cycle over which the PM phase is approximately quadratic. This temporal gating suppresses contributions from the non-ideal regions of the sinusoidal phase and produces a smoother comb envelope than phase modulation alone (Supplementary Fig. 2a(iii)).

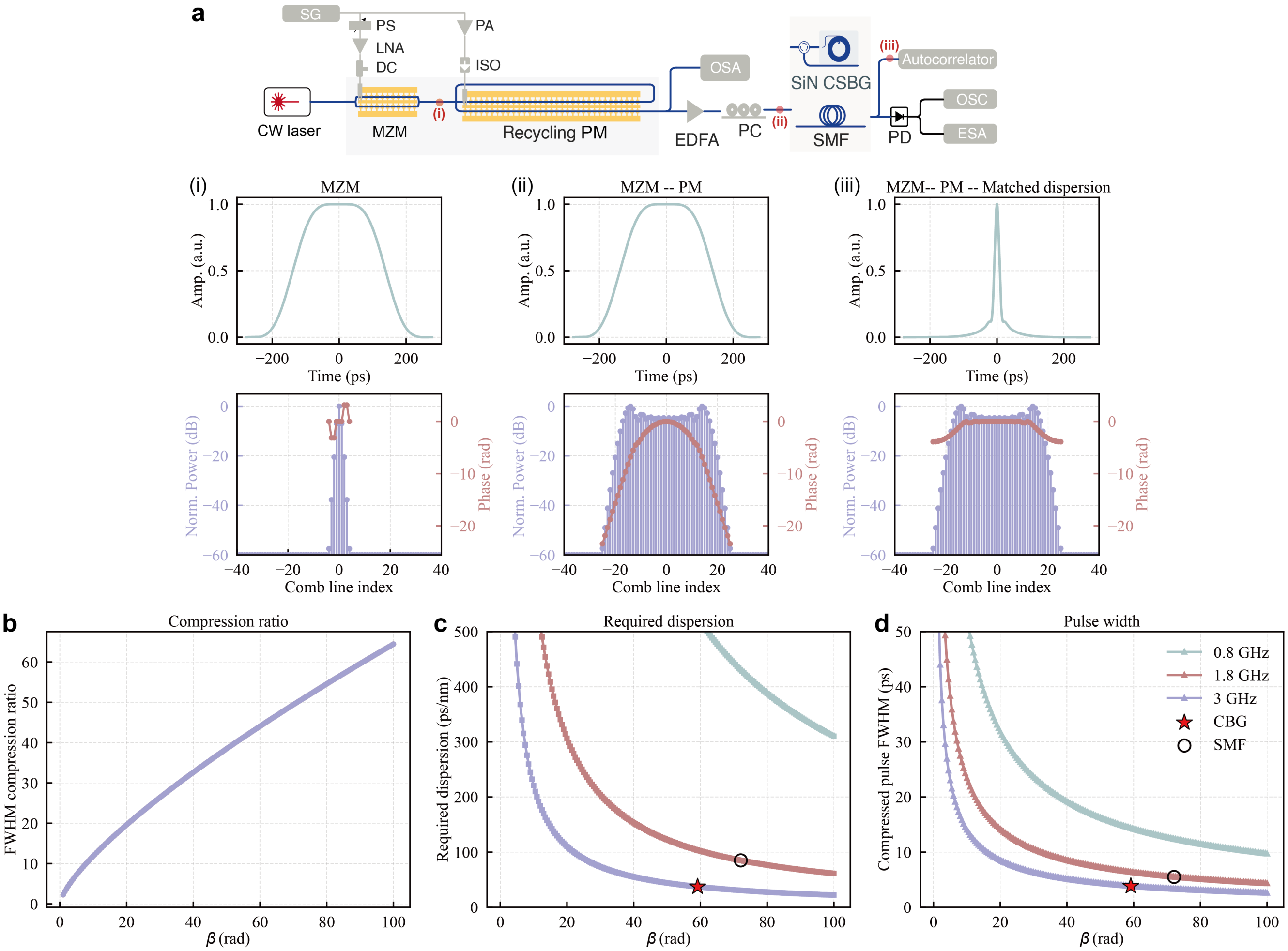

**Supplementary Fig. 2 | EO-comb-based pulse-generation principle and scaling. a**, EO-comb-based pulse-generation workflow. (i) MZM output: The MZM parameters are adjusted to produce an approximately rectangular temporal gating window. (ii) MZM–PM output: The PM phase is adjusted to produce a quasi-quadratic phase profile within the approximately rectangular temporal gating window defined by the MZM, thereby enabling an approximately linear time-to-frequency mapping. (iii) MZM–PM output after dispersion: A suitable dispersive element, such as optical single-mode fiber (SMF) or a SiN CSBG, compensates the spectral phase of the comb lines and enables pulse formation. **b**, Compression ratio versus PM modulation index. **c**, The required dispersion is determined by the repetition rate and the modulation depth. Generally, increasing either the modulation depth or the repetition rate reduces the amount of dispersion required for pulse compression. The marked point indicates the CSBG dispersion used experimentally. **d**, The relationship between pulse duration and modulation index $\beta$ at different repetition rates.

The EO-comb bandwidth and number of generated lines increase approximately linearly with the PM modulation index $\beta$, leading to more generated comb lines. As shown in Supplementary Fig. 2b, the FWHM-based compression ratio also increases approximately linearly with the modulation index over the simulated range.

The required dispersion can be estimated from the local quadratic approximation of the sinusoidal phase modulation. For a phase modulator driven at angular frequency $\Omega = 2\pi f_{rep}$, the applied temporal phase can be written as $\phi_{PM}(t) = \beta \cos(\Omega \cdot t)$, where $\beta$ is the modulation index. Near the maximum of the microwave cycle, this phase is locally approximated as $\phi_{PM}(t) \approx \beta - \beta \cdot \frac{\Omega^2 t^2}{2}$. The corresponding instantaneous angular-frequency shift is therefore $\delta\Omega(t) = \frac{\delta\phi}{\delta t}$, and the local chirp rate is:

$$\frac{d\delta\Omega}{dt} = \frac{d^2\phi_{PM(t)}}{dt^2} \approx -\beta \cdot \Omega^2 \tag{1}$$

A dispersive element with group-delay dispersion (GDD), $\Phi_2$ introduces a frequency-dependent delay $\tau(\delta\Omega) = \Phi_2 \cdot \delta\Omega$. After propagation through this dispersive element, a temporal slice initially located at time $t$ is shifted approximately to $t + \Phi_2 \cdot \delta\Omega(t)$. Temporal focusing occurs when this output time becomes nearly independent of the original time $t$, which requires $1 + \Phi_2 \cdot \frac{\mathrm{d}\delta\Omega}{\mathrm{dt}} \approx 0$. Thus, the matched group-delay dispersion follows

$$\Phi_2 \approx \frac{1}{\beta\left(2\pi f_{rep}\right)^2} \tag{2}$$

The sign of $\Phi_2$ depends on whether the useful temporal aperture is chosen around the maximum or minimum of the phase modulation and on the sign convention for dispersion. In the frequency domain, this corresponds to flattening the EO comb spectral phase so that the comb lines add coherently and approach the transform-limited waveform. This scaling indicates that low-repetition-rate EO combs require a larger dispersion for pulse compression, whereas increasing the modulation index—and hence the number of comb lines participating in compression—reduces the required dispersion (Supplementary Fig. 2c) and simultaneously shortens the compressed pulse duration (Supplementary Fig. 2d).

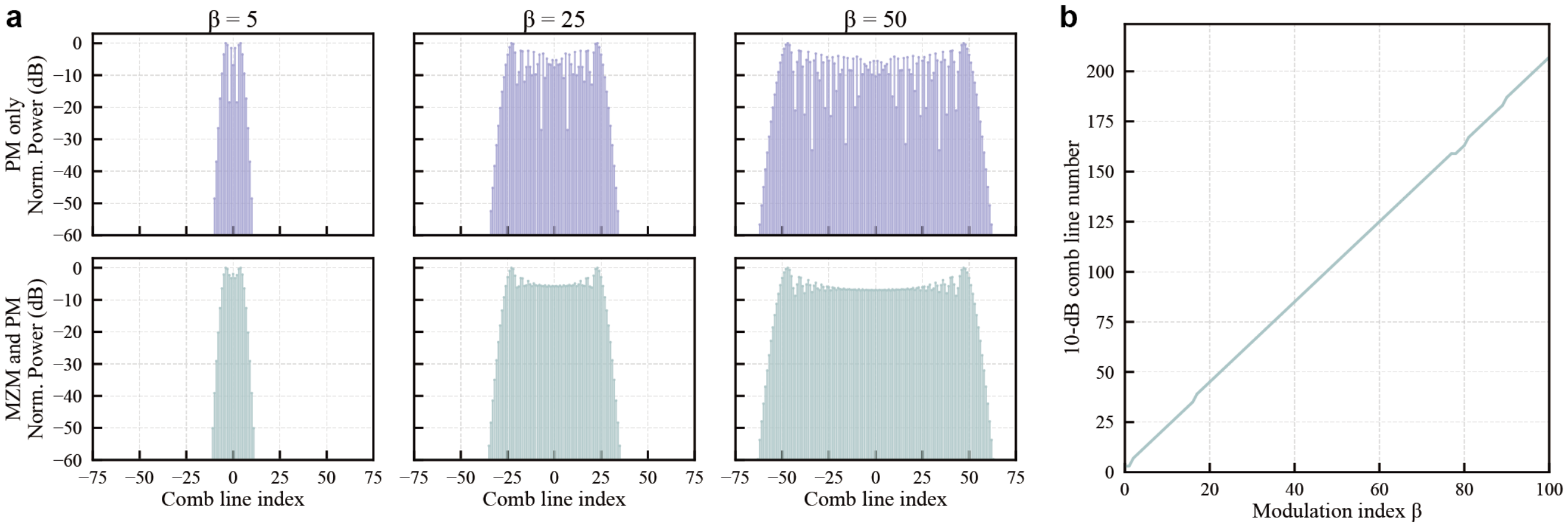

**Supplementary Fig. 3 | Dependence of the EO comb on modulation index. a**, Calculated spectra generated by a single PM (top) and by a cascaded MZM–PM (bottom) for $\beta = 5$, 25 and 50. Increasing $\beta$ increases the number of generated comb lines, whereas amplitude shaping by the MZM suppresses the strongly oscillatory Bessel-function envelope and produces a substantially flatter spectrum. **b**, Calculated number of comb lines lying within 10 dB of the strongest line as a function of $\beta$.

Supplementary Fig. 3 illustrates the dependence of the EO-comb bandwidth and spectral flatness on the PM modulation depth $\beta$. For a single PM, the $n$th comb-line power follows $|J_n(\beta)|^2$. Increasing $\beta$ therefore broadens the spectrum and increases the number of generated lines, but the oscillatory Bessel-function distribution results in a strongly nonuniform envelope. Cascading an MZM with the PM introduces amplitude shaping before phase modulation. With appropriate MZM bias and radio-frequency phase, the MZM gates a monotonic region of the PM-induced chirp and redistributes power among the sidebands, producing a substantially flatter comb without changing the bandwidth scaling set primarily by $\beta$ (Supplementary Fig. 3a). Over the simulated range, the number of lines within 10 dB of the strongest line follows the empirical approximation $N_{10\mathrm{dB}} \approx 2\beta + 1$, consistent with the nearly linear dependence in Supplementary Fig. 3b.

## Supplementary Note 3. Pulse-energy, peak-power, and compression-ratio normalization

To compare pulse-generation performance across sources with different repetition rates, we use quantities normalized to the average optical power. At fixed average optical power, the energy per pulse is inversely proportional to the repetition rate, whereas the peak power depends on both the repetition rate and the compressed pulse width. The definitions of normalized pulse energy, normalized peak power and compression ratio used in this comparison are given below. The pulse repetition period is set by the applied RF frequency, $T_{rep} = \frac{1}{f_{rep}}$, where $f_{rep}$ is the comb repetition rate. For the EO-comb pulse generator, we define the compression ratio $C$ as:

$$C = \frac{T_{rep}/2}{\tau_{out}} \tag{3}$$

where $\tau_{out}$ is the deconvolved intensity FWHM after compression. Since a sinusoidally driven EO waveform provides one useful chirped temporal aperture within approximately half of the RF period, $T_{\mathrm{rep}}/2$ is used as the effective uncompressed window. Thus, $C$ represents the ratio between the initial chirped temporal aperture and the deconvolved pulse duration after dispersion compensation. The time lens refocuses the optical energy within each chirped temporal aperture into one compressed pulse. Neglecting loss, the energy contained in each pulse is related to the average optical power by

$$E_{pulse} = \frac{P_{avg}}{f_{rep}} \tag{4}$$

The pulse energy normalised by the average power is

$$\xi = \frac{E_{pulse}}{P_{avg}} = \frac{1}{f_{rep}} \tag{5}$$

This normalised pulse energy has units of time and is reported in $\frac{nJ}{W}$,(where $1nJ \cdot W^{-1} = 1ns$). It depends only on the repetition rate and directly reflects the energy-per-pulse advantage of lower-repetition-rate operation at fixed average optical power. The peak power is calculated based on an FWHM $\tau_{out}$ and pulse energy $E_{pulse}$ : $P_{pulse} = \frac{E_{pulse}}{\tau_{out}} = \frac{P_{avg}}{f_{rep} \cdot \tau_{out}}$. The peak power normalised by the average input power is therefore:

$$\mathrm{P} = \frac{P_{peak}}{P_{ave}} = \frac{1}{f_{rep} \cdot \tau_{out}} = \frac{T_{rep}}{\tau_{out}} = 2 \cdot C \tag{6}$$

## Supplementary Note 4. Pulse-pumped PPLN second-harmonic generation

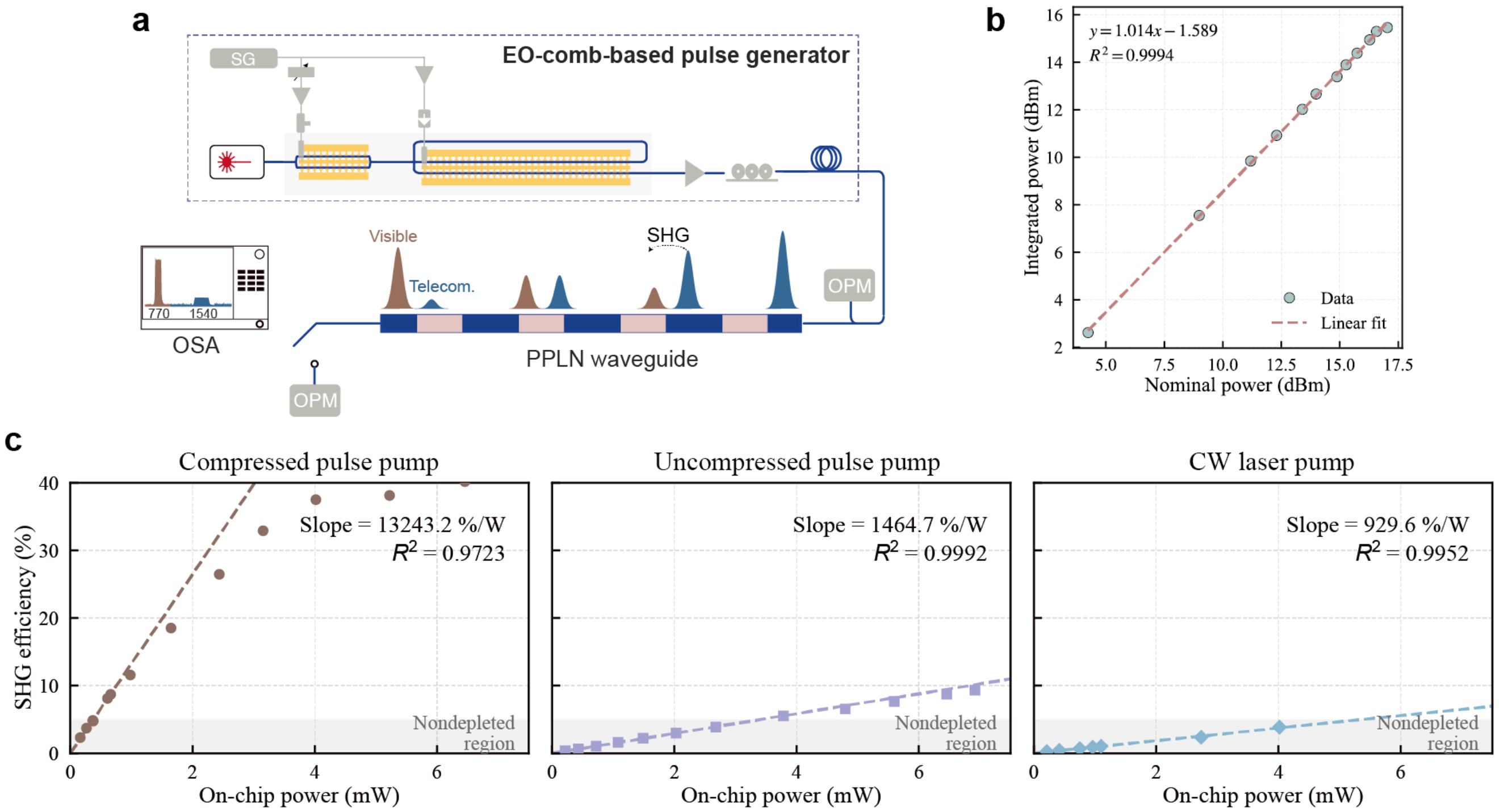

**Supplementary Fig. 4 | Experimental and calibration details of compressed-pulse-pumped PPLN second-harmonic generation. a**, Experimental setup for PPLN SHG-efficiency measurements, including optical-power calibration. **b,** Calibration of OSA-integrated visible-band power against nominal power; the dashed line is a linear fit. **c**, SHG conversion efficiency as a function of calibrated on-chip pump power for compressed-pulse, uncompressed-pulse and CW pumping; shaded regions indicate the undepleted data used for linear fitting.

We first characterise the quasi-phase-matching (QPM) response of the periodically poled lithium niobate (PPLN) waveguide, calibrate the telecom-band fundamental power and visible-band second-harmonic power, and then extract the normalised SHG efficiencies for CW, uncompressed and compressed-pulse pumping. We define each enhancement factor as the ratio of fitted normalised efficiencies under the same on-chip average fundamental-power convention.

The PPLN waveguide provides the quasi-phase-matched $\chi^{(2)}$ interaction that converts the telecom-band pump near 1542 nm to the visible second-harmonic band near 771 nm. Because the pump pulse has a finite optical bandwidth, the wavelength-dependent QPM response of the PPLN waveguide must be characterized before comparing different pump waveforms. The QPM response determines which part of the pump spectrum can efficiently contribute to SHG and also sets the spectral acceptance bandwidth used in the enhancement-factor simulation.

For efficiency extraction, the launched fundamental power and collected second-harmonic power are converted to on-chip input and output powers, respectively. For telecom-band pump power $P_{in}$, defined as the average fundamental power coupled into the PPLN waveguide, we use a two-step calibration. First, a variable attenuator controls the input power and a 90:10 coupler provides a monitor signal (Supplementary Fig. 4a). The normalized PPLN SHG response was measured by scanning a low-power CW telecom pump across the phase-matching band and recording the generated visible-band SHG signal. The measured and simulated QPM responses are shown in main Fig. 3b. The resulting curve represents the normalized QPM power response, rather than the complex field response.

Second, we calibrate the coupling loss between fiber and chip. The measured telecom-band through-chip loss is 12 dB, corresponding to 6 dB per facet under a symmetric-coupling assumption. We used an optical spectrum analyser (OSA) to obtain the output visible power. We first calibrated the OSA-integrated power against the nominal power (Supplementary Fig. 4b). After correcting for the insertion loss, the power obtained from OSA-based spectral integration agrees well with the directly measured power. The linear fit gives a slope close to unity and an $R^2$ value close to 1, confirming the validity of the OSA-based power analysis. From this comparison, the insertion loss associated with the OSA measurement path is estimated to be approximately 1.58 dB. To obtain the on-chip PPLN output power, we measured a visible-band coupling loss of 9 dB per facet. The larger visible-band loss is consistent with the use of lensed fibres optimised for the telecom band.

In the weak-conversion regime, the generated second-harmonic power follows a quadratic dependence on the average fundamental pump power,

$$P_{2\omega} = \eta P_{\omega}^{2}$$

where $\eta$ is the normalized SHG efficiency. In this convention, $\eta$ has units of $W^{-1}$, and is reported as % $W^{-1}$ after multiplying by 100. Equivalently, the power conversion efficiency $\eta_{conv} = \frac{P_{2\omega}}{P_{\omega}}$ scales linearly with the average power. We therefore extract the normalized SHG efficiency by linearly fitting the measured conversion efficiency as a function of the calibrated on-chip pump power in the weak-conversion regime. The normalised SHG efficiency was extracted only from the low-power region where the power conversion efficiency remained sufficiently small, so that pump depletion and back-conversion could be neglected. In practice, we used data points with $\eta_{conv} < 5\%$ and verified that the conversion efficiency increased linearly with the average pump power in this range. This ensures that the fitted slope corresponds to the small-signal normalized SHG efficiency. The detailed fitting result is shown in Supplementary Fig. 4c.

The device and calibration parameters are summarised in Supplementary Table 1. The fitted efficiencies and enhancement factors are reported in Supplementary Table 2.

**Supplementary Table 1 | Device and calibration parameters**

| | | |
|---|---|---|
| PPLN device | PPLN length | 1 cm |
| | Poling period | 4.3 $\mu m$ |
| | Centre wavelength | 1541.8 nm |
| | QPM bandwidth | 2.1 nm |
| Calibration value | Telecom coupling loss | 6 dB per facet |
| | Visible coupling loss | 9 dB per facet |
| | OSA insertion loss | 1.58 dB |
| | OSA resolution | 0.05 nm |
| | SHG integration window | 770–772 nm |
| | Maximum conversion efficiency used for fitting | 5% |

**Supplementary Table 2 | SHG efficiencies and enhancement factors**

| Pump format | Normalized efficiency (% $W^{-1}$) | Fitting $R^2$ | Enhancement factor |
|---|---|---|---|
| CW laser | 929.6 | 0.9952 | 1 |
| Uncompressed pulse | 1464.7 | 0.9992 | 1.58 |
| Compressed pulse | 13243.2 | 0.9723 | 14.2 |

## Supplementary Note 5. Enhancement-factor simulation versus repetition rate and comb-line number

We model CW, uncompressed and compressed-pulse pumping of the PPLN waveguide using a frequency-domain SHG model in the weak-conversion regime (Supplementary Fig. 5a). The fundamental field is assumed to be undepleted, so the generated second-harmonic field is quadratic in the fundamental field and the SHG power scales quadratically with the average fundamental power. All three pump states are normalised to the same average fundamental power before calculating the second-harmonic output.

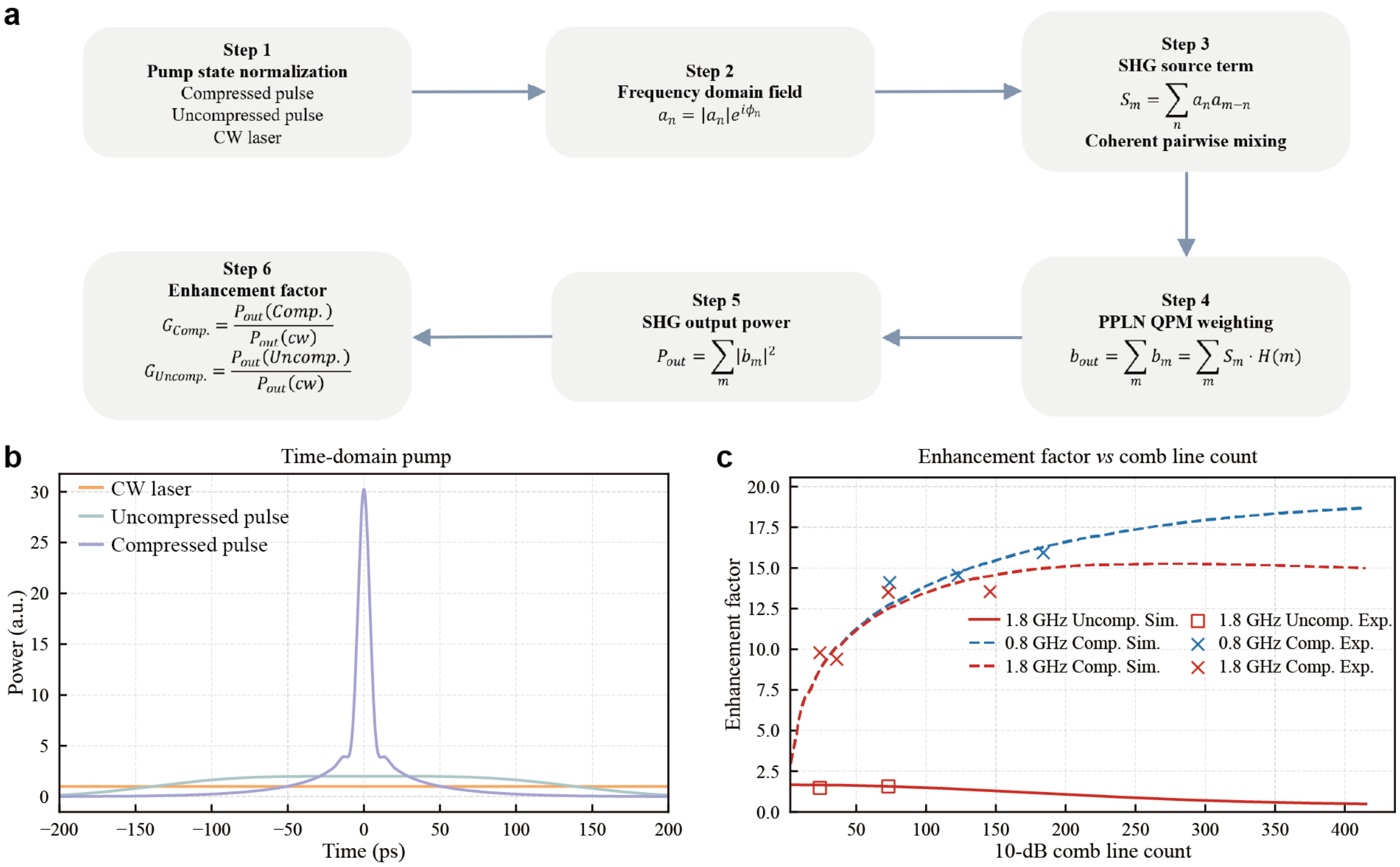

**Supplementary Fig. 5 | Frequency-domain model of the SHG enhancement. a**, Workflow used to calculate the PPLN output for CW, uncompressed and compressed-pulse pumping. **b**, Normalised time-domain input powers for the three pump states at equal average fundamental power. **c**, Calculated and measured enhancement factors versus the 10-dB comb-line count at repetition rates of 0.8 and 1.8 GHz.

We model CW, uncompressed and compressed-pulse pumping of the PPLN waveguide using a frequency-domain SHG model in the weak-conversion regime (Supplementary Fig. 5a). The fundamental field is assumed to be undepleted, so the generated second-harmonic field is quadratic in the fundamental field and the SHG power scales quadratically with the average fundamental power. All three pump states are normalised to the same average fundamental power before calculating the second-harmonic output.

We start with the slowly varying coupled mode equation for SHG [3]. In the simulation, group-velocity walk-off is neglected and the interacting fields are described in a common retarded-time frame. This approximation is used to calculate the relative enhancement factor in the weak-conversion regime.

$$\frac{\partial A_b(z,t)}{\partial z} = i\kappa_b A_a^2(z,t)e^{i\Delta kz} \tag{7}$$

where $A_b$ and $A_a$ are the slowly varying field envelopes of the second-harmonic and fundamental waves, respectively. $\kappa_b$ is the nonlinear coupling coefficient, and $\Delta k = k_b - 2k_a - K_{QPM}$. In the undepleted-pump approximation ($|A_b| \ll |A_a|$), fundamental field $A_a$ is fixed by the input pump waveform $A_a(z,t) \approx A_a(0,t)$. The second-harmonic field is:

$$A_b(L,t) = i\kappa_b A_a^2(0,t)\int_0^L e^{i\Delta kz}dz = i\kappa_b L e^{\frac{i\Delta kL}{2}} sinc\left(\frac{\Delta kL}{2}\right)A_a^2(0,t) \tag{8}$$

We define the PPLN field-response function $H(\Delta k) = e^{i\Delta k\frac{L}{2}}sinc(\frac{\Delta kL}{2})$. The output second-harmonic field is therefore $A_b(L,t) = i\kappa_b LH(\Delta k)A_a^2(0,t)$.

For a comb-like pump field, the input fundamental envelope can be written as $A_a(0,t) = \sum_n a_n e^{-in\Omega_{rep}\cdot t}$, where $a_n = |a_n|e^{i\phi_n}$ is the complex amplitude of the $n$-th comb line and $\Omega_{rep} = 2\pi \cdot f_{rep}$. Correspondingly, the output of the second-harmonic field can be expanded as $A_b(L,t) = \sum_m b_m e^{-im\Omega_{rep}\cdot t}$. Using the discrete comb representation, the generated field amplitude at the $m$-th second-harmonic comb line is given by:

$$b_m = i\kappa_b L\sum\nolimits_n a_n a_{m-n}H_{n,m-n} \tag{9}$$

where $H_{n,m-n} = e^{\frac{i\Delta k_{n,m-n}L}{2}}sinc\left(\frac{\Delta k_{n,m-n}L}{2}\right)$. Since the EO-comb bandwidth used in the simulation is limited to less than 5 nm, the frequency-dependent phase mismatch associated with the dispersion within the fundamental comb is small over the relevant bandwidth for a 1-cm PPLN waveguide, i.e. $\left|\beta_{2,\omega}\left(\frac{\Delta\Omega_{comb}}{2}\right)^2 L\right| \ll 1$, where $\beta_{2,\omega} = \frac{d^2k_\omega}{d\omega^2}$ is the GVD of fundamental mode, $\Delta\Omega_{comb}$ is the total EO-comb bandwidth, and $L$ is PPLN length. For the EO-comb bandwidth considered here, the pair-dependent variation of the phase-matching response among fundamental comb-line pairs contributing to the same second-harmonic frequency is neglected. The PPLN response is therefore treated as an effective response that depends only on the generated second-harmonic frequency. This approximation is sufficient for calculating the relative enhancement factor in the weak-conversion regime. We therefore neglect the pair-dependent variation of the fundamental-wave dispersion and approximate the response for all fundamental comb-line pairs generating the same second-harmonic frequency as

$$H_{n,m-n} \approx H\left(\omega_0 + \frac{m\Omega_{rep}}{2}, \omega_0 + \frac{m\Omega_{rep}}{2}\right) \equiv H_m \tag{10}$$

Under this approximation, the simplified model is

$$b_m = i\kappa_b L H_m \sum\nolimits_n a_n a_{m-n} \tag{11}$$

For the generated second-harmonic field, the total power is:

$$P_{2\omega} = \sum\nolimits_m \left|b_m\right|^2 = \left|\kappa_b L\right|^2 \sum\nolimits_m |H_m|^2 \left|\sum\nolimits_n a_n a_{m-n}\right|^2 \tag{12}$$

Before calculating the SHG output, we normalise the input comb amplitudes to the same average fundamental power,

$$\sum\nolimits_n \left|a_n\right|^2 = P_{avg} \tag{13}$$

where $P_{avg}$ is the average fundamental power at the input of the PPLN waveguide. The increased nonlinear response of the compressed-pulse state is not introduced as an additional empirical factor, but arises naturally from the coherent summation of the normalized comb lines after spectral-phase compensation, as shown in Supplementary Fig. 5. We define the enhancement factor $G$ as:

$$G = \frac{\sum\nolimits_m \left|H_m \sum\nolimits_n a_n a_{m-n}\right|^2}{\left|H_0\right|^2 P_{avg}^2} \tag{14}$$

## Supplementary Note 6. Dual-comb spectroscopy theory and reconstruction algorithm

The combined dual-comb signal is split into a sample arm passing through the gas cell and a reference arm bypassing the gas cell. After off-resonance power balancing of the two arms, the sample and reference RF spectra are acquired simultaneously and converted to the optical-frequency domain. The molecular transmittance is then recovered from the tooth-resolved sample/reference RF power difference, with a square-root correction applied to account for the fact that the RF beat-power ratio scales approximately as the square of the single-pass optical intensity transmittance. Broadband coverage is obtained by tuning the pump wavelength and stitching the reconstructed spectral segments. The final spectrum is compared with a HITRAN-based acetylene transmittance calculation to evaluate the reconstruction accuracy.

In the dual-comb measurement, two EO combs with slightly different repetition rates are combined and detected after propagation through the sample or reference arm. The repetition rates are $f_{rep,1} = f_{rep}$ and $f_{rep,2} = f_{rep} + \Delta f$, where $f_{rep}$ is the optical comb spacing and $\Delta f$ is repetition-rate detuning. In our experiment, $f_{rep} = 1.8GHz$ and $\Delta f = 1kHz$. An acousto-optic modulator provides an RF offset ($f_{AOM}$), which shifts the centre-frequency difference away from zero. The $n$-th optical comb-line pair is down-converted to the RF frequency:

$$f_{RF,n} = f_{AOM} + n\Delta f \tag{15}$$

The corresponding optical frequency is assigned as:

$$\nu_n = \nu_{pump} + nf_{rep} \tag{16}$$

where $\nu_{pump}$ is the optical pump frequency used for EO-comb generation. Therefore, each resolved RF comb tooth can be mapped to a specific optical sampling point. The optical sampling interval is determined by $f_{rep}$, while the RF comb-tooth spacing is determined by $\Delta f$. This mapping transfers a broad optical spectrum to an RF bandwidth accessible to lower-bandwidth electronics.

After the two EO combs are combined, the dual-comb optical signal is split into two arms. One arm passes through the gas cell and serves as the sample arm, while the other arm bypasses the gas cell and serves as the reference arm. Before the spectroscopy measurement, the relative optical powers of the two arms are calibrated using a continuous-wave optical input. The laser wavelength is tuned away from the molecular absorption lines, and a variable optical attenuator in the reference arm is adjusted until the reference-arm optical power matches the sample-arm optical power. This off-resonance balancing compensates for static loss imbalance between the two arms and provides a common baseline for differential reconstruction.

During the dual-comb measurement, the sample and reference RF spectra are acquired simultaneously. This simultaneous acquisition suppresses low-frequency fluctuations, such as slow optical-power drift, RF-gain drift, and environmental perturbations, because such fluctuations are common to the two arms. For each acquisition, the time-domain dual-comb interferograms from the sample and reference arms are Fourier transformed to obtain the corresponding RF spectra. The RF power of each comb tooth is extracted at the expected RF frequencies, and the RF tooth index is then mapped to the optical wavelength or frequency using the relation above. The sample and reference RF spectra are compared tooth by tooth after mapping to the optical domain. In the RF-power dB scale, the differential spectrum is written as $P_{trans}(\mu_n) = P_{s,RF,dB}(\mu_n) - P_{r,RF,dB}(\mu_n)$, where $P_{s,RF,dB}(\mu_n)$ and $P_{r,RF,dB}(\mu_n)$ are the RF powers of the $n$-th dual-comb tooth measured from the sample and reference arms, respectively. Since the reference arm is balanced to the sample arm at an off-resonance wavelength, the differential RF spectrum mainly captures the molecular absorption introduced by the gas cell.

Because both optical comb fields forming each RF beat propagate through the gas cell in the sample arm, the measured RF beat power scales approximately as the square of the single-pass optical transmittance. The optical transmittance is therefore obtained by taking the square root of the sample/reference RF power ratio, or equivalently by applying a factor-of-two correction in the dB-domain differential spectrum, i.e. $T_{dB}(\nu_n) = \frac{1}{2}[P_{s,RF,dB}(\nu_n) - P_{r,RF,dB}(\nu_n)]$.

## Supplementary Note 7. Dual-RF-drive high-line-count EO comb generation for gas sensing

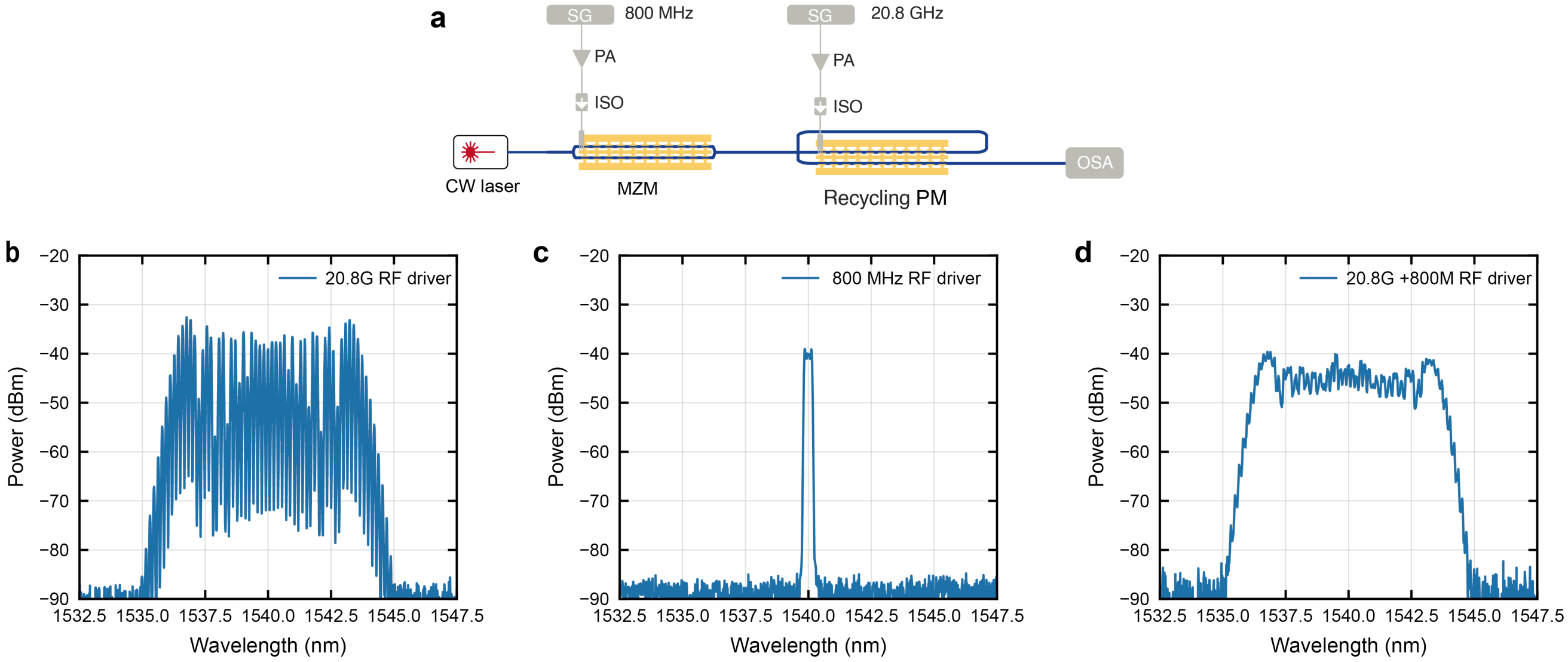

**Supplementary Fig. 6 | Dual-RF-drive EO-comb generation.** **a**, Experimental setup comprising an 800-MHz-driven Mach–Zehnder modulator followed by a 20.8-GHz-driven recycling phase modulator. **b**, Optical spectrum with only the 20.8-GHz RF drive. **c**, Optical spectrum with only the 800-MHz RF drive. **d**, Optical spectrum with both drives.

Dual-RF driving provides a direct way to combine a broad EO-comb envelope with a fine comb spacing. In this experiment, the 20.8-GHz RF branch creates the broad coarse-comb envelope, whereas the 800-MHz drive increases the line density inside that envelope, which is useful for dense spectral sampling in gas-sensing-oriented measurements.

The setup is shown in Supplementary Fig. 6a. A CW laser first passes through an 800-MHz-driven Mach-Zehnder modulator and then through a 20.8-GHz-driven recycling phase modulator. Each RF branch includes a signal generator, power amplifier and RF isolator, and the output optical spectrum is recorded by an optical spectrum analyser. The three measured conditions are 20.8-GHz-only driving, 800-MHz-only driving and simultaneous 20.8GHz + 800 MHz driving.

The single-drive measurements show the different roles of the two modulation frequencies (Supplementary Fig. 6a). With only the 20.8-GHz RF branch, the 10-dB span is 948 GHz and corresponds to approximately 47 coarse comb lines when counted with the measured 20.8-GHz coarse spacing (Supplementary Fig. 6b). With only the 800-MHz drive, the comb spacing is much finer, but the 10-dB span narrows to 46 GHz, corresponding to approximately 58 lines (Supplementary Fig. 6c).

When the two RF drives are applied together (Supplementary Fig. 6d), the spectrum keeps the terahertz-scale coarse envelope while acquiring the dense line spacing set by the 800-MHz drive. The 10-dB span is 983 GHz: this corresponds to approximately 48 coarse orders when counted with the 20.8-GHz spacing, or approximately 1230 fine comb lines when counted with the 800-MHz spacing. Thus, the dual-drive case mainly fills a broad coarse envelope with many more inferred comb lines. Compared with the 20.8-GHz-only case, the optical span remains similar but the line count inferred from the measured span and known spacing increases by more than one order of magnitude; compared with the 800-MHz-only case, the 10-dB optical span expands by more than twenty times.

## Supplementary reference